\documentclass[aps,pra,superscriptaddress,reprint,nofootinbib]{revtex4-1}

\usepackage{graphicx}
\usepackage{amsmath,amssymb}
\usepackage{color}
\usepackage{hyperref}
\hypersetup{hidelinks,hypertexnames=false}
\usepackage{fancyhdr}
\usepackage{etoolbox}

\let\MainSection\section
\let\MainSubsection\subsection
\usepackage{titlesec}
\let\SISection\section
\let\SISubsection\subsection
\let\section\MainSection
\let\subsection\MainSubsection

\renewcommand{\bibliography}[1]{}
\providecommand{\bibinfo}[2]{#2}
\DeclareRobustCommand{\SkipTocEntry}[5]{}

\makeatletter
\def\JY@separate@join#1#2#3{%
  \@if@empty{#2}{%
    \frontmatter@footnote{#3}%
  }{%
    #2\comma@space\frontmatter@footnote{#3}%
  }%
}

\def\JY@printnotes#1{%
  \begingroup
    \let\@join\JY@separate@join
    #1%
  \endgroup
}

\def\doauthor#1#2#3{%
  \ignorespaces#1\unskip\@listcomma
  \begingroup
    #3%
  \@if@empty{#2}
    {\endgroup{}{}}
    {\endgroup{\comma@space}{}\JY@printnotes{#2}}%
  \space\@listand
}

\makeatother

\begin{document}

\makeatletter
\def\@bibsetup#1{\setlength{\topsep}{0pt}\NATx@bibsetnum{#1}}
\patchcmd{\endthebibliography}{\label{LastBibItem}}{}{}{}
\makeatother

\title{
Synthesizing single-photon spectra with a programmable temporal-pixel array\texorpdfstring{\\}{}
}

\newcommand{\affZJU}{
State Key Laboratory of Extreme Photonics and Instrumentation,
College of Information Science and Electronic Engineering,
Zhejiang University, Hangzhou, China
}

\newcommand{\affRUB}{
Experimental Physics VI, Ruhr University Bochum,
Bochum, Germany
}

\newcommand{\affbaqis}{
Beijing Academy of Quantum Information Sciences, Beijing, China
}

\newcommand{\affZJUIC}{College of Integrated Circuits, Zhejiang University, Hangzhou, China}

\newcommand{\affMicroNano}{
Zhejiang Key Laboratory of Micro-Nano Quantum Chips and Quantum Control,
School of Physics, Zhejiang University, Hangzhou, China
}

\newcommand{\affNUS}{
Department of Electrical and Computer Engineering,
National University of Singapore, Singapore, Singapore
}

\newcommand{\affNUSMSE}{
Department of Materials Science and Engineering,
National University of Singapore, Singapore, Singapore
}

\author{Hang-Yu Ge}
\thanks{These authors contributed equally to this work.}
\affiliation{\affZJU}

\author{Jun-Yong Yan}
\thanks{These authors contributed equally to this work.}
\email[Email to: ]{jy.yan@nus.edu.sg}
\affiliation{\affNUS}

\author{Jun-Ji Chen}
\affiliation{\affZJU}

\author{Hans-Georg Babin}
\affiliation{\affRUB}

\author{Yongzheng~Ye}
\affiliation{\affZJU}

\author{Kai~Gao}
\affiliation{\affZJU}

\author{Lulu Chen}
\affiliation{\affZJUIC}

\author{Lai Zhou}
\affiliation{\affbaqis}

\author{Zhidong Lyu}
\affiliation{\affZJU}

\author{Xianbin Yu}
\affiliation{\affZJU}

\author{Zhaoyang Zhang}
\affiliation{\affZJU}

\author{Di Zhu}
\affiliation{\affNUSMSE}

\author{\\Cheng-Wei~Qiu}
\affiliation{\affNUS}

\author{Da-Wei Wang}
\affiliation{\affMicroNano}

\author{Arne Ludwig}
\affiliation{\affRUB}

\author{Wei E. I. Sha}
\affiliation{\affZJU}

\author{Yunyan Zhang}
\email[Email to: ]{yunyanzhang@zju.edu.cn}
\affiliation{\affZJUIC}

\author{Feng Liu}
\email[Email to: ]{feng\_liu@zju.edu.cn}
\affiliation{\affZJU}

\begin{abstract}
{Shaping single-photon spectra enables control over light–matter interactions and multiphoton interference, opening new possibilities for quantum information technologies. However, current approaches to programmable spectral shaping rely on lossy filtering or pump-intensive nonlinear processes, leaving deterministic, high-speed and coherent synthesis of user-defined spectra for existing single photons elusive. Here, inspired by the pixelated phase control of metasurfaces and exploiting space--time duality, we introduce a programmable temporal-pixel array (PTPA), in which an electro-optic phase modulator imprints inverse-designed temporal phase profiles onto optical wavepackets, deterministically redistributing their spectral amplitudes into target distributions. Interfacing the PTPA with a quantum-dot single-photon source, we generate diverse single-photon spectra while preserving high purity (99.38\%) and indistinguishability (95.9\%). Rapidly reconfiguring the PTPA between successive photons emitted 12.66~ns apart tunes their Hong–Ou–Mandel visibility from 21.2\% to 91.2\% and reveals quantum beats between spectrally mismatched photons. Furthermore, we demonstrate spread-spectrum encoding and decoding of single photons with 50 codes and an average crosstalk below $-10$~dB. By bringing programmable spectral shaping into the single-photon regime, the PTPA offers an intrinsically lossless, photon-by-photon reconfigurable resource for engineering quantum light, with applications in quantum light sources, high-dimensional quantum information processing and quantum networks.

}
\end{abstract}

\maketitle

The spectrum of a single photon plays a central role in light–matter interactions, multiphoton interference and information encoding, making spectral control a key capability for photonic quantum technologies~\cite{Kues2019NPhoton,Lu2023Optica,Brecht2015}. Tuning single-photon frequency and bandwidth enables interfacing dissimilar quantum emitters with each other or with quantum memories~\cite{Zaske2012,weber2019twophoton,Akopian2011,Thomas2024SciAdv}. More generally, spectral shaping can generate structured frequency superpositions for quantum metrology~\cite{dv49-gwsb,Lyons2018SciAdv,Chen2019npjQI} and implement spread-spectrum encoding for noise-resilient quantum communication~\cite{belthangady2010hiding,Travis2011Quantum}. These diverse applications require deterministic, filter-free, and rapidly reconfigurable synthesis of tailored single-photon spectra while preserving single-photon purity and indistinguishability.

For classical light, programmable spectral shaping has progressed from Fourier-transform pulse shapers~\cite{Weiner2000} to integrated platforms~\cite{Liu2025,Yanagimoto2026}. However translating these methods directly to single photons poses new challenges. Conventional pulse shapers and pixelated nano-opto-electro-mechanical gratings~\cite{Liu2025} operate as linear time-invariant filters. They reshape spectral intensity through selective attenuation of existing frequency components, at the expense of single-photon transmission efficiency~\cite{Senellart2017}. Programmable nonlinear waveguides can synthesize tailored laser spectra through second-harmonic generation~\cite{Yanagimoto2026}. Yet adapting the same architecture to reshape single-photon spectra has not been achieved. Consequently, deterministic, filter-free shaping of versatile user-defined spectra for existing single photons remains largely open.

\begin{figure*}[htbp]
	\includegraphics[width=1\linewidth]{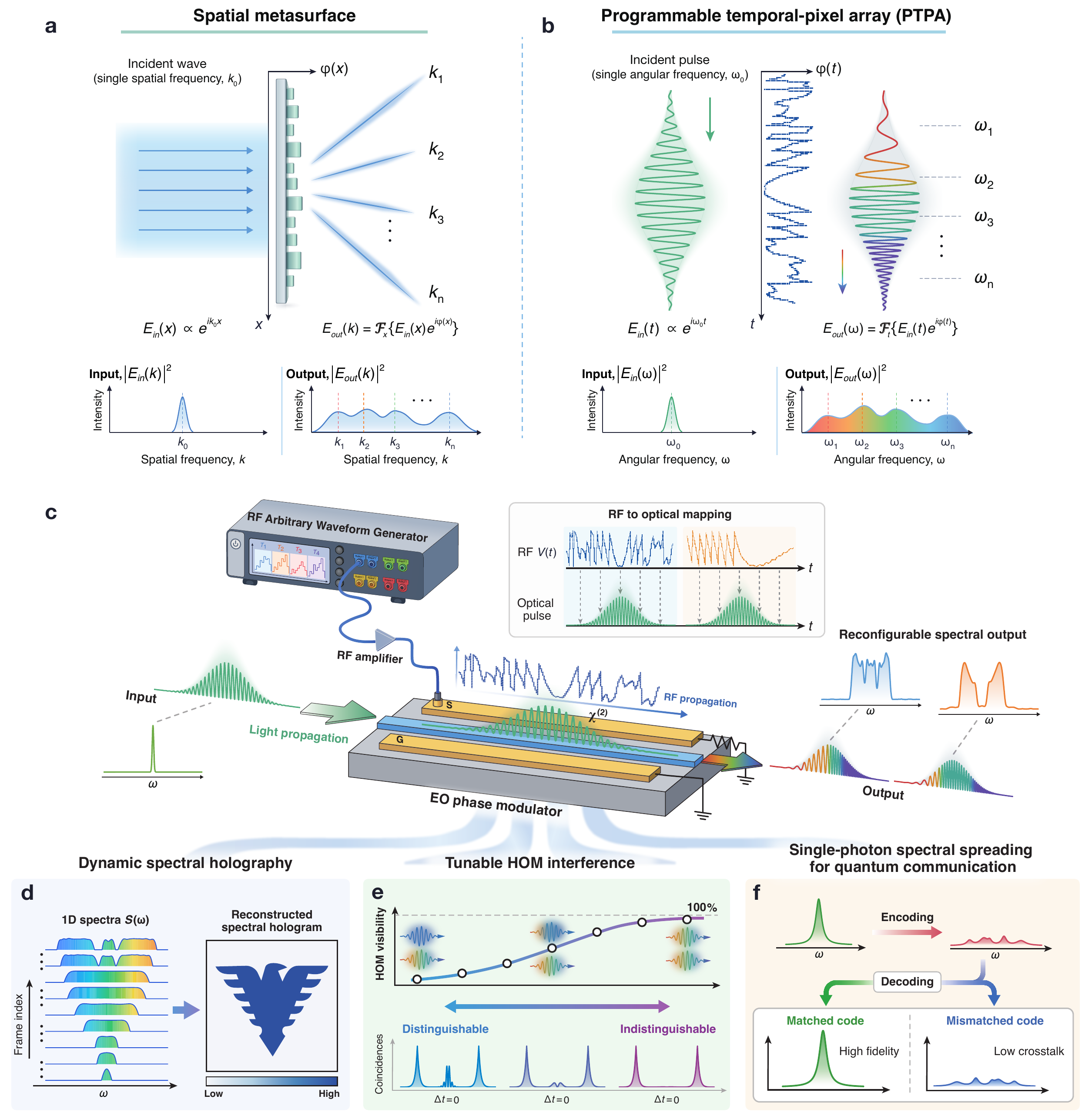}
    \caption{\textbf{Principle and capabilities of the programmable temporal-pixel array (PTPA).}
    \textbf{a}, Spatial metasurface holography. A spatial phase profile $\varphi(x)$ transforms a collimated incident wave with transverse wavevector $k_0$ into a tailored spatial-frequency distribution.
    \textbf{b}, Temporal analogue. An electrically programmed temporal phase profile $\varphi(t)$ reshapes the spectrum of a transform-limited wavepacket centered at angular frequency $\omega_0$. In \textbf{a} and \textbf{b}, $\mathcal{F}_x$ and $\mathcal{F}_t$ denote the spatial and temporal Fourier transforms, respectively.
    \textbf{c}, Experimental implementation. An EO ($\chi^{(2)}$) phase modulator driven by amplified RF waveforms $V(t)$ from an AWG imprints the temporal phase $\varphi(t)=\pi V(t)/V_{\pi}$ onto the optical wavepacket, enabling phase-only spectral synthesis. Inset, temporal mapping of the RF waveform onto successive optical pulses.
    \textbf{d}, Dynamic spectral holography. Sequentially programmed spectra $S(\omega)$ form a two-dimensional spectral hologram spanned by the angular frequency ($\omega$) and frame index ($T$).
    \textbf{e}, Tunable HOM interference. Adjusting the modulation amplitude ratio applied to successive single photons controls their spectral overlap and hence their interference visibility.
    \textbf{f}, Single-photon spectral spreading for quantum communication. The PTPA encodes a single photon into a broadened spectrum. A matched decoder restores the original narrowband spectrum, whereas a mismatched decoder leaves the photon spectrally spread, enabling low inter-code crosstalk.
    AWG, arbitrary waveform generator; EO, electro-optic; HOM, Hong--Ou--Mandel; RF, radio frequency.
    }
\label{Fig:principle}
\end{figure*}

In order to address this challenge, we draw inspiration from metasurfaces, which have established a powerful paradigm for light manipulation~\cite{Yu2014NatMater,zheng2015metasurface,Ma2025QM}. By varying the phase across subwavelength pixels in space, metasurfaces shape an incident field into designed spatial-frequency patterns (Fig.~\ref{Fig:principle}a). However, static metasurfaces leave optical frequencies unchanged. More recent time-modulated metasurfaces mainly produce frequency shifts or discrete sidebands, rather than arbitrary spectra~\cite{Shcherbakov2019NC,Sisler2024NNano}. Guided by space--time duality~\cite{kolner1994spacetime,salem2013application}, we transfer this spatial-pixel concept into the temporal domain. Treating time as a pixelated phase coordinate allows a designed temporal phase to redistribute light across optical frequencies~(Fig.~\ref{Fig:principle}b).

In this work, we introduce a programmable temporal-pixel array (PTPA), in which the phase imposed on a single-photon wavepacket is discretized into a sequence of individually programmable temporal pixels. Given a user-defined target spectrum, the PTPA applies an inverse-designed temporal phase that coherently redistributes the spectral amplitude of the wavepacket through deterministic, phase-only modulation, realizing programmable spectral holography. The operating principle of the PTPA is first demonstrated through dynamic spectral holography with classical optical pulses. We then apply PTPA to single photons to generate a variety of tailored spectra and verify their key quantum optical properties. The shaped photons simultaneously retain a single-photon purity of $(99.38\pm0.44)\%$ and a Hong--Ou--Mandel (HOM) visibility of $(94.7\pm1.3)\%$ [$(95.9\pm1.5)\%$ after correction]. Building on this capability, we demonstrate two applications. The rapid reconfigurability of the PTPA allows photon-by-photon tuning of indistinguishability and the observation of quantum beats in the time domain. The HOM visibility of successive photons emitted 12.66~ns apart is tuned from $(21.2\pm10.0)\%$ to $(91.2\pm2.2)\%$. Beyond two-photon interference, we further demonstrate single-photon spread-spectrum encoding and decoding and reveal how the number of distinguishable channels scales with the code-set size. These results establish the PTPA as a versatile platform for coherent spectral-mode engineering of quantum light, with prospects for high-dimensional photonic information processing and reconfigurable quantum networks.

\addtocontents{toc}{\SkipTocEntry}
\section*{Programmable temporal-pixel array concept}

The principle of temporal spectral holography is illustrated in Figs.~\ref{Fig:principle}a, b. In conventional spatial holography, a metasurface imposes a position-dependent phase profile $\varphi(x)$ on an incident optical field $E_{\mathrm{in}}(x)$, and diffraction maps the modulated field onto its spatial-frequency distribution (Fig.~\ref{Fig:principle}a),
\begin{equation}
    E_{\mathrm{out}}(k) = \mathcal{F}_{x}\left\{E_{\mathrm{in}}(x)\,e^{i\varphi(x)}\right\}.
    \label{Spatial metasurface principle}
\end{equation}
An analogous operation can be implemented in the time domain by replacing the spatial phase profile with a time-dependent phase $\varphi(t)$. As shown in Fig.~\ref{Fig:principle}b, the PTPA imprints $\varphi(t)$ onto an incident wavepacket $E_{\mathrm{in}}(t)$; in the absence of dispersion within the modulator, the output spectral amplitude is the Fourier transform of the modulated field,
\begin{equation}
    E_{\mathrm{out}}(\omega) = \mathcal{F}_{t}\left\{E_{\mathrm{in}}(t)\,e^{i\varphi(t)}\right\}.
    \label{Temporal metasurface principle}
\end{equation}
Because $|e^{i\varphi(t)}| = 1$, the modulation leaves the temporal intensity unchanged and is therefore intrinsically lossless. By Parseval's theorem~\cite{Saleh2019}, the total spectral energy is also conserved, so a suitably designed $\varphi(t)$ redistributes spectral amplitude, rather than removing it, to approach a target intensity profile. The temporal pixels of the PTPA, set by the waveform sampling interval, are much shorter than the optical wavepacket.

We implement this concept using an electro-optic (EO) phase modulator based on the strong $\chi^{(2)}$ nonlinearity of lithium niobate, driven by an arbitrary waveform generator (AWG) followed by a radio frequency (RF) amplifier (Fig.~\ref{Fig:principle}c). The amplified RF waveform $V(t)$ applied to the modulator directly maps onto the temporal phase of the optical wavepacket, $\varphi(t) = \pi V(t)/V_{\pi}$, where $V_{\pi}$ is the half-wave voltage.

Unlike conventional modulation schemes based on predefined phase functions~\cite{Sosnicki2023,Zhu2022,paudel2018generation}, spectral holography requires $\varphi(t)$ to be inverse-designed for a specified output. We retrieve it with a Gerchberg--Saxton (GS) algorithm~\cite{gerchberg1972practical}, previously adapted to generate multi-frequency spectra of continuous-wave lasers for atomic and molecular physics~\cite{Holland2021NJP}. The algorithm alternates between the time and frequency domains, imposing the known input amplitude $|E_{\mathrm{in}}(t)|=\sqrt{I_{\mathrm{in}}(t)}$ in the former and the target amplitude $|E_{\mathrm{out}}(\omega)|=\sqrt{I_{\mathrm{out}}(\omega)}$ in the latter while retaining the phase during each amplitude replacement (Supplementary Note 2). The retrieved waveform is then refined by experimental feedback to compensate for non-idealities of the RF and EO components (Methods), including their finite bandwidth, dispersion and nonlinearity. This combination of inverse design and feedback-assisted optimization enables programmable spectral synthesis.

This target-driven architecture establishes a flexible paradigm for deterministic spectral engineering and supports diverse applications. By dynamically switching between phase profiles programmed on the PTPA for successive optical pulses, distinct target spectra can be assembled into two-dimensional spectral holograms (Fig.~\ref{Fig:principle}d). At the single-photon level, the PTPA enables real-time tuning of spectral overlap between successive single photons, providing control over their distinguishability and the resulting two-photon interference (Fig.~\ref{Fig:principle}e). Moreover, a pair of complementary phase profiles can encode and subsequently recover a single-photon spectrum, forming the basis of spread-spectrum quantum communication (Fig.~\ref{Fig:principle}f).

\addtocontents{toc}{\SkipTocEntry}
\section*{Dynamic spectral holography}

\begin{figure*}[htbp]
	\includegraphics[width=1\linewidth]{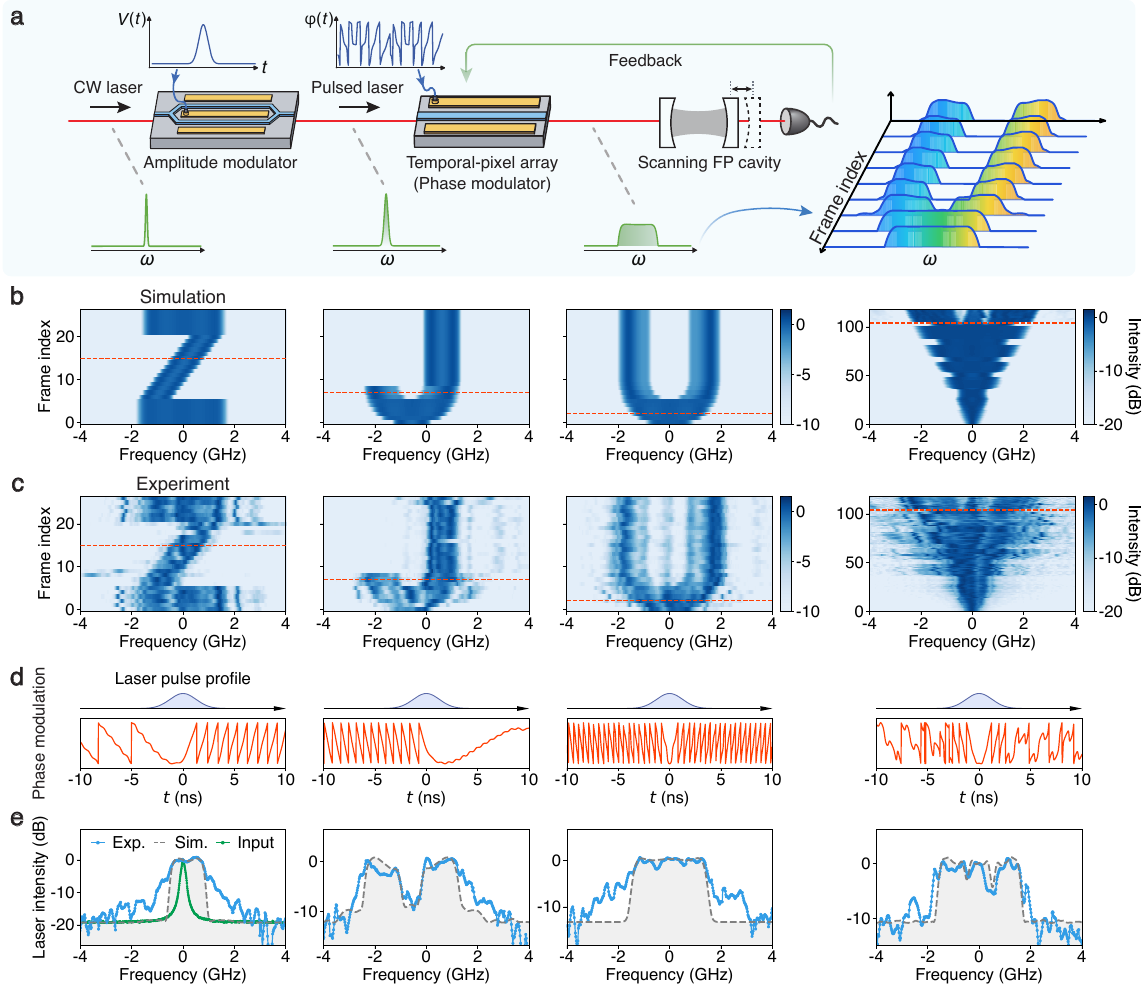}   \caption{\textbf{Dynamic spectral holography with laser pulses.}
    \textbf{a}, Experimental setup. A 782-nm CW laser is carved into Gaussian pulses by an AWG-driven EO amplitude modulator. The FWHM of Gaussian pulses is 3~ns and the repetition period is 100~ns. For each target spectrum, the required phase profile is computed with the GS algorithm and applied to the pulses by an EO phase modulator driven by the same AWG. The output spectra are measured with a scanning FP cavity followed by a detector, and the RF drive signal is iteratively adjusted on the basis of the measured spectra.
    \textbf{b}, Simulated spectral holograms of the phase-modulated Gaussian pulses.
    \textbf{c}, Corresponding measured spectral holograms.
    \textbf{d}, Schematic of the incident laser pulses (top) and the phase modulation applied to them (bottom).
    \textbf{e}, Simulated (gray) and measured (blue) spectra extracted along the dashed lines in \textbf{b} and \textbf{c}, respectively. The measured spectrum of the unmodulated Gaussian pulse (bottom left, green line) is shown for reference.
}
\label{Fig:laser}
\end{figure*}

To validate the capability of our proposed PTPA to synthesize complex, user-defined spectra, we first demonstrate programmable spectral holography using classical optical pulses~(Fig.~\ref{Fig:laser}a). An EO amplitude modulator carves Gaussian pulses with a full width at half maximum (FWHM) of 3~ns from a continuous-wave (CW) laser. The pulses subsequently pass through an EO phase modulator, with both modulators driven by the same AWG. The shaped spectra are characterized using a scanning Fabry--P\'erot (FP) cavity followed by a power meter or a superconducting nanowire single-photon detector (SNSPD) (Methods and Extended~Data~Fig.~\ref{fig:setup}).

To reduce the required modulation amplitude, the phase retrieved from the GS algorithm is wrapped to $[-\pi,\pi]$, and the resulting profile $\varphi(t)$ is applied to the optical pulses. The fidelity of spectral synthesis depends critically on two experimental parameters: the relative delay between the optical pulse and the modulation waveform, which determines the portion of the phase profile sampled by the wavepacket, and the RF amplitude, which sets the modulation depth and hence the output spectral distribution. For each target spectrum, we therefore perform a two-dimensional scan of both parameters and use the measured spectrum as feedback to identify an initial operating point (Supplementary Note 3). The waveform is further refined by a simulated-annealing algorithm (Methods). These procedures compensate for deviations from ideal phase modulation and improve the agreement between designed and measured spectra.

With this optimized modulation scheme, we demonstrate dynamic spectral holography by sequentially applying phase profiles designed for different target spectra. Each spectral hologram is constructed from a series of individually programmed spectra, allowing complex two-dimensional patterns to be synthesized through their sequential acquisition. As representative demonstrations, we reconstruct three letter-shaped holograms forming ``ZJU'', each comprising 27 spectra, as well as an eagle-shaped hologram representing the Zhejiang University logo from 119 spectra. The simulated and experimentally reconstructed holograms are presented in Figs.~\ref{Fig:laser}b, c, respectively, with the corresponding temporal phase profiles shown in Fig.~\ref{Fig:laser}d. Representative simulated and measured spectra, selected along the red dashed lines in Figs.~\ref{Fig:laser}b, c, are compared in Fig.~\ref{Fig:laser}e, illustrating the agreement between the designed and measured spectral distributions. These results demonstrate the versatility of inverse-designed temporal phase modulation for reconfigurable spectral synthesis.

\begin{figure*}[htbp]
\includegraphics[width=1\linewidth]{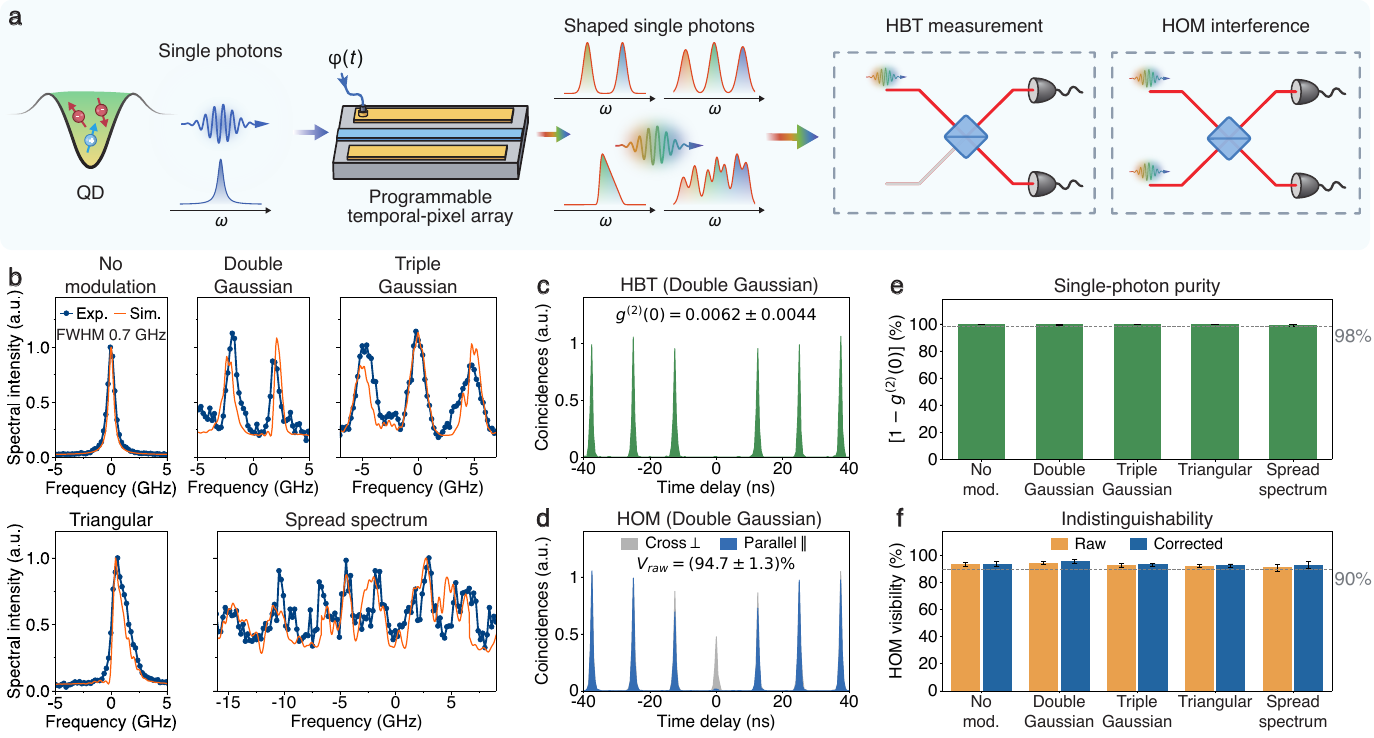}   \caption{\textbf{Spectrally shaped single photons retaining high purity and indistinguishability.}
\textbf{a}, Experimental setup. Single photons emitted by a GaAs/AlGaAs QD are shaped by an EO phase modulator, forming various spectral profiles. The shaped photons are characterized in HBT and HOM setups to evaluate single-photon purity and indistinguishability (Methods).
\textbf{b}, Single-photon spectra with and without phase modulation, measured with a scanning FP cavity. The unmodulated spectrum exhibits a Lorentzian profile with an FWHM of 0.7~GHz (blue circles, top left), 1.32 times the simulated Fourier-transform-limited linewidth (orange line). PTPA modulation produces double-Gaussian (top center), triple-Gaussian (top right), triangular (bottom left) and spread-spectrum (bottom right) profiles, all showing good agreement between experiment and simulation.
\textbf{c},\textbf{d}, HBT (\textbf{c}) and HOM (\textbf{d}) coincidence histograms for photons shaped into the double-Gaussian spectrum in \textbf{b}. The measurements yield a single-photon purity of $(99.38\pm0.44)\%$ ($1 - g^{(2)}(0)$)  and a raw (corrected) HOM visibility of $V_{\mathrm{raw}}=(94.7\pm1.3)\%$ ($V_{\mathrm{corrected}}=(95.9\pm1.5)\%$). The uncertainties in $g^{(2)}(0)$ and $V_{\mathrm{raw}}$ arise from Poissonian fluctuations in the coincidence counts (Methods).
\textbf{e},\textbf{f}, Single-photon purity (\textbf{e}) and HOM visibility (\textbf{f}) for the spectral profiles in \textbf{b}. All shaped photons retain single-photon purities above 98\% and corrected HOM visibilities above 92\%. The uncertainties in corrected HOM visibility are determined by the uncertainties of $g^{(2)}(0)$ and $V_{\mathrm{raw}}$ (Methods).}
\label{Fig:single-photon}
\end{figure*}

\addtocontents{toc}{\SkipTocEntry}
\section*{Coherent spectral shaping of single photons}

We next extend programmable spectral synthesis to single photons, aiming to tailor their spectra without compromising their quantum optical properties. We generate single photons by phonon-assisted excitation of a GaAs/AlGaAs QD housed in a cryostat (Methods). By applying different inverse-designed temporal phase profiles (Fig.~\ref{Fig:single-photon}a), we synthesize a range of tailored spectral distributions, including double-Gaussian, triple-Gaussian, asymmetric triangular and broadband spectra. Compared with the narrowband Lorentzian spectrum of unmodulated photons (Extended~Data~Fig.~\ref{fig:spectrum_and_TRPL}), the resulting spectra exhibit pronounced and programmable reshaping (Fig.~\ref{Fig:single-photon}b), demonstrating coherent spectral synthesis at the single-photon level. As no spectral filtering is involved, the spectral shaping based on PTPA introduces no intrinsic loss, namely, for all spectral profiles, the ratio of single-photon counts with the RF drive switched on and off remains close to unity (Extended~Data~Fig.~\ref{fig:Modulation loss}). Photon loss arises solely from fiber-to-chip coupling of the modulator, independent of the target spectrum, and could be reduced using hybrid integrated platforms~\cite{Elshaari2020,Wang2025QDLN}.

High single-photon purity and indistinguishability are essential for quantum information applications~\cite{Senellart2017}. In theory, ideal phase-only modulation preserves both properties. For two photons normalized wavepackets $E_{\mathrm{in},1}(t)$ and $E_{\mathrm{in},2}(t)$, indistinguishability is quantified by their squared wavepacket overlap $\mathcal{M}$. When the two photons experience temporal phase profiles $\varphi_1(t)$ and $\varphi_2(t)$, respectively, this overlap becomes
\begin{equation}
\mathcal{M}=\left|\int_{-\infty}^{\infty}E_{\mathrm{in},1}^{*}(t)E_{\mathrm{in},2}(t)\,e^{i[\varphi_2(t)-\varphi_1(t)]}\,\mathrm{d}t\right|^2.
\label{eq:wavepacket_overlap}
\end{equation}
If $\varphi_1(t)=\varphi_2(t)$, the modulation-induced phases cancel, so the initial overlap is preserved regardless of how strongly the spectra are reshaped, and $\mathcal{M}=1$ for initially identical photons.

However, in practice, relative timing fluctuations between the photons and modulation waveforms, as well as imperfections in the RF modulation, may introduce differences in the applied phase profiles and consequently degrade photon indistinguishability. It is therefore essential to verify experimentally that the spectral shaping preserves both single-photon purity and indistinguishability. To this end, we perform Hanbury Brown and Twiss (HBT) and HOM measurements. The single-photon purity is quantified as $1-g^{(2)}(0)$ (Fig.~\ref{Fig:single-photon}c). Photon indistinguishability is characterized by the HOM interference visibility, defined as
\begin{equation}
    V_{\mathrm{HOM}} = 1 - \frac{A_{\parallel}}{A_{\perp}},
    \label{HOM visibility}
\end{equation}
where $A_{\parallel}$ and $A_{\perp}$ denote the central coincidence peak areas for co-polarized (blue) and cross-polarized (gray) photons, respectively (Fig.~\ref{Fig:single-photon}d).

The unmodulated photons exhibit a single-photon purity of $(99.77\pm0.16)\%$ and a raw (corrected) HOM visibility of $(93.4\pm1.7)\%$ [$(93.9\pm1.7)\%$]. All spectrally shaped photons maintain purities above 98\% and corrected HOM visibilities exceeding 92\% (Fig.~\ref{Fig:single-photon}e,f). In particular, for the double-Gaussian spectrum, we obtain a single-photon purity of $(99.38\pm0.44)\%$ and HOM visibilities of $(94.7\pm1.3)\%$ (raw) and $(95.9\pm1.5)\%$ (corrected) (Fig.~\ref{Fig:single-photon}c,d).
The HBT and HOM coincidence histograms for the other spectral profiles are presented in Extended~Data~Fig.~\ref{fig:Rawdata for fig-3}.
The small variations in purity and visibility between measurements show no correlation with the extent of spectral reshaping and are attributed to day-to-day fluctuations in the source conditions and the alignment of the HOM interferometer. These results confirm that substantial spectral reshaping can be achieved without noticeable degradation of single-photon purity or indistinguishability.

\addtocontents{toc}{\SkipTocEntry}
\section*{Tunable photon indistinguishability}

Beyond preserving the quantum properties of single photons, tuning their indistinguishability provides a control knob for multiphoton interference. Varying photon indistinguishability has been harnessed to trace the transition of multiphoton interference in integrated networks~\cite{Tillmann2015}, engineer spatially structured quantum states~\cite{Schiano2024}, and switch between coherent and classical transport in quantum simulations~\cite{Somhorst2023}. Furthermore, time-resolved interference between spectrally distinct photons facilitates quantum-limited frequency metrology~\cite{Maggio2025}.

\begin{figure*}[htbp]
\includegraphics[width=1\linewidth]{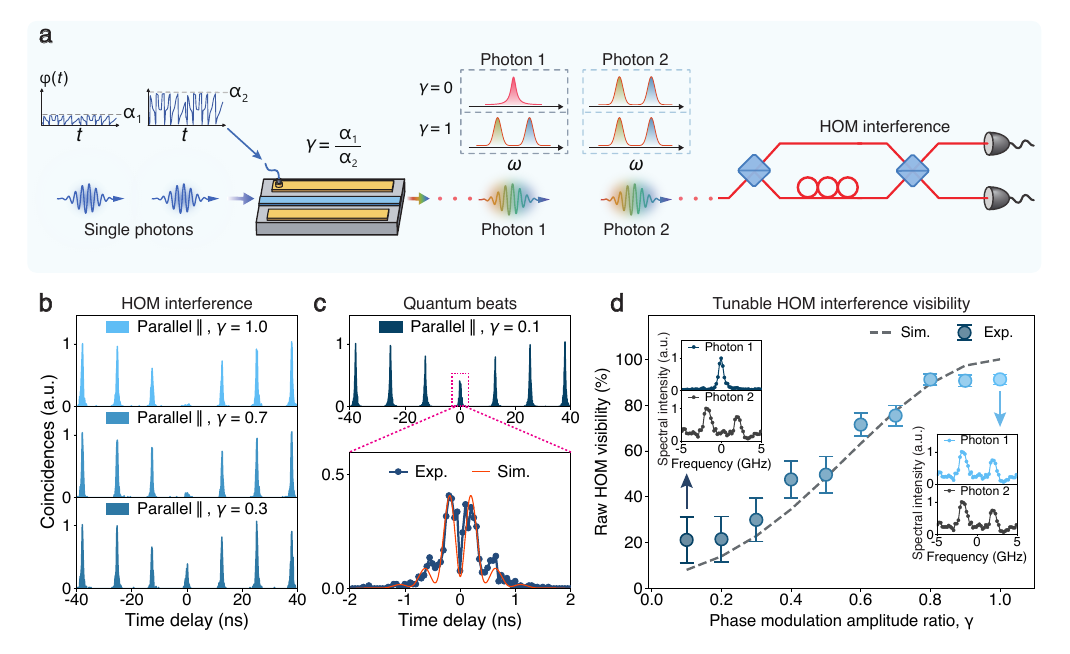}
\caption{\textbf{Tunable two-photon interference and quantum beats.}
\textbf{a}, Experimental setup. Successive photons separated by 12.66~ns pass through the EO phase modulator, where each photon experiences a phase profile $\varphi(t)$ with independently adjustable amplitudes $\alpha_1$ and $\alpha_2$. Varying the amplitude ratio $\gamma=\alpha_1/\alpha_2$ tunes the differential phase $(\alpha_2-\alpha_1)\varphi(t)$ and spectral overlap $\mathcal{M}$.
\textbf{b}, Co-polarized HOM coincidence histograms at $\gamma=1.0$ (top), 0.7 (middle) and 0.3 (bottom).
\textbf{c}, Co-polarized HOM coincidence histogram at $\gamma=0.1$ (top) and an enlarged view of the central peak (bottom), revealing quantum beats. Orange line: simulation.
\textbf{d}, Raw HOM visibility (dark- to light-blue circles) versus $\gamma$, increasing from $(21.2\pm10.0)\%$ to $(91.2\pm2.2)\%$, together with simulations (gray dashed line). Insets, spectra of the interfering photons at $\gamma=0.1$ (top left) and $\gamma=1.0$ (bottom right). Error bars represent one standard deviation, estimated by propagating Poissonian counting uncertainties (Methods).}
\label{Fig:HOM-gate}
\end{figure*}

Our PTPA enables nanosecond-scale electronic tuning of photon indistinguishability through the spectral degree of freedom. To demonstrate this capability, we apply a rapidly reconfigurable RF waveform to individually shape the spectra of two successive photons emitted 12.66~ns apart. The waveform comprises two consecutive segments sharing the same phase pattern $\varphi(t)$, with independently adjustable amplitude scaling factors $\alpha_1$ and $\alpha_2$ (Fig.~\ref{Fig:HOM-gate}a). According to Eq.~\ref{eq:wavepacket_overlap}, the overlap of the two single-photon wavepackets is governed by the differential phase $(\alpha_2-\alpha_1)\varphi(t)$, which can be tuned by varying the amplitude ratio $\gamma=\alpha_1/\alpha_2$. At $\gamma=1.0$, both photons experience identical phase transformation, preserving their initial overlap. As $\gamma$ increases from 0.1 to 1.0, the HOM visibility increases from $(21.2\pm10.0)\%$ to $(91.2\pm2.2)\%$, demonstrating continuous control over a broad range of photon indistinguishability (Figs.~\ref{Fig:HOM-gate}b--d). This dependence agrees well with our simulation (Methods). HOM coincidence histograms for all values of \(\gamma\) are shown in Extended~Data~Fig.~\ref{fig:Rawdata for fig-4}.

For photons with a large spectral mismatch (Fig.~\ref{Fig:HOM-gate}d, left insets), we further observe pronounced quantum beats in the central HOM coincidence peak (Fig.~\ref{Fig:HOM-gate}c, bottom). The differential phase modulation causes the two-photon interference to vary with the detection delay, resulting in the oscillatory coincidence fringes. Programmable spectral shaping thus enables rapid  control over both the integrated visibility and the temporal structure of two-photon interference.

\begin{figure*}[htbp]
\includegraphics[width=.9\linewidth]{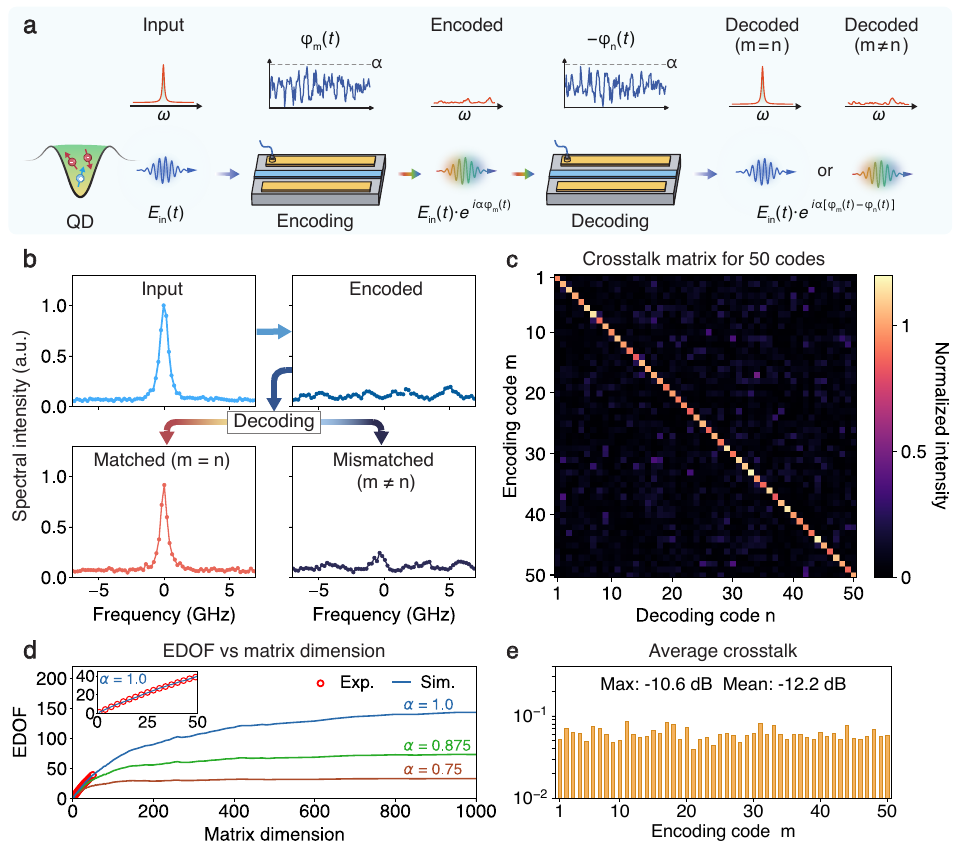}
\caption{\textbf{Spread-spectrum encoding and decoding of single photons.}
\textbf{a}, Experimental setup. A first EO phase modulator applies an encoding phase $\alpha\varphi_{m}(t)$ to the incident single-photon wavepacket $E_{\mathrm{in}}(t)$, broadening its spectrum. Here $\alpha$ is the scaling factor of phase modulation. A second EO phase modulator applies a decoding phase $-\alpha\varphi_{n}(t)$, yielding $E_{\mathrm{in}}(t)\,e^{i\alpha[\varphi_{m}(t)-\varphi_{n}(t)]}$. For matched decoding ($m=n$) the phases cancel and the original spectrum is restored; for mismatched decoding ($m\neq n$) the spectrum remains broadened.
\textbf{b}, Single-photon spectra without modulation (top left), after encoding (top right), after matched decoding (bottom left) and mismatched decoding (bottom right), all normalized to the unmodulated spectrum.
\textbf{c}, Measured crosstalk matrix of 50 spread-spectrum codes, normalized to the mean diagonal value.
\textbf{d}, Effective degrees of freedom (EDOF) versus matrix dimension and modulation amplitude. Red circles, experiment; colored lines, simulations for different amplitude scaling factors $\alpha$. Inset, simulation (blue line, $\alpha=$ 1.0) and experiment (red circles) for matrix dimensions up to 50.
\textbf{e}, Inter-code crosstalk calculated by averaging off-diagonal elements of each encoding code in \textbf{c}, remaining below $-10$~dB for all 50 codes.}
\label{Fig:matrix}
\end{figure*}

\addtocontents{toc}{\SkipTocEntry}
\section*{Single-photon spectral spreading for quantum communication}

Programmable spectral control further provides a route to quantum spread-spectrum communication. Spread-spectrum modulation enhances resilience to narrowband noise~\cite{belthangady2010hiding} while enabling multiple users to share a single communication channel~\cite{garciaescartin2015quantum,lukens2014orthogonal,hayat2012multidimensional}. Here, we exploit the reprogrammability of the PTPA to generate and evaluate distinct spread-spectrum codes. Each code specifies a phase waveform $\varphi_m(t)$, whose inverse $-\varphi_m(t)$ serves as the matched decryption key, establishing an encoding--decoding channel for an individual user. Experimentally, a first EO phase modulator imparts $\alpha\varphi_m(t)$ to broaden the spectrum of an incident photon with temporal wavepacket $E_{\mathrm{in}}(t)$, and a second modulator applies the synchronized waveform $-\alpha\varphi_n(t)$ for decoding (Fig.~\ref{Fig:matrix}a). Here, $\alpha$ is a common amplitude scaling factor, yielding the decoded spectrum
\begin{equation}
I_{mn}(\omega) = \lvert \mathcal{F}_{t}\{E_{\mathrm{in}}(t)e^{i\alpha[\varphi_{m}(t) - \varphi_{n}(t)]}\} \rvert^{2}.
\label{decoded-spectrum}
\end{equation}
Matched decoding ($m=n$) cancels the phase modulation and restores the original narrowband Lorentzian profile, whereas mismatched decoding ($m \neq n$) produces a broad spectral distribution (Fig.~\ref{Fig:matrix}b).

To assess the scalability of our PTPA-based scheme, we generate up to 200 spread-spectrum codes. The corresponding broadened single-photon spectra are shown in Extended~Data~Fig.~\ref{fig:200-spread-spectra}. In addition to code-set size, inter-code crosstalk is a key metric for practical multi-user operation. We evaluate the experimental crosstalk matrix for a representative subset of 50 codes, yielding a $50\times50$ matrix $C$. Its rows and columns index the encoding and decoding waveforms, respectively. For each pair $(m, n)$, we sum the decoded spectral intensity within a detection window of bandwidth $B$ centered at the input central frequency:
\begin{equation}
C_{mn} = \sum_{\lvert \omega\rvert < \pi B}I_{mn}(\omega) = \sum_{\lvert f\rvert < B/2}I_{mn}(2\pi{f}),
\label{matrix element}
\end{equation}
where $B$ is 1.14 times the FWHM of the input spectrum (Methods). In the normalized crosstalk matrix (Fig.~\ref{Fig:matrix}c), diagonal elements correspond to matched pairs ($m=n$), where phase cancellation restores the input spectrum and yields a strong signal within the detection window (Fig.~\ref{Fig:matrix}b). By contrast, the much weaker off-diagonal elements ($m\neq n$) reflect inter-code crosstalk from uncompensated spectral broadening. Quantifying each code's crosstalk from the off-diagonal elements in its row (Methods), we obtain an average crosstalk below $-10$~dB across all mismatched pairs (Fig.~\ref{Fig:matrix}e).

In general, the number of distinguishable user channels is fundamentally limited by the phase-modulation depth, bandwidth and duration. To examine how this number scales with the size of the code set, we calculate the effective degrees of freedom (EDOF)~\cite{yuan2021electromagnetic} (Supplementary Note 4) from the singular values $\sigma_k$ of simulated crosstalk matrices incorporating realistic experimental parameters (Methods):
\begin{equation}
    \mathrm{EDOF} = \frac{\left(\sum_{k}\sigma_{k}\right)^{2}}{\sum_{k}\sigma_{k}^{2}}.
    \label{DoF}
\end{equation}

In the initial regime (matrix dimension up to 50), the EDOF increases approximately linearly (Fig.~\ref{Fig:matrix}d inset), in good agreement with that extracted from experimentally determined crosstalk matrix (Fig.~\ref{Fig:matrix}c). At larger matrix dimensions, simulations predict a gradual plateau (Fig.~\ref{Fig:matrix}d) as additional codes begin to overlap within the finite bandwidth and time window. The height of this plateau increases with modulation amplitude scaling factor $\alpha$, because stronger phase modulation spreads the spectrum more broadly and thereby suppresses crosstalk.

\addtocontents{toc}{\SkipTocEntry}
\section*{Discussion}

We have introduced a programmable temporal-pixel array that translates the pixelated phase control of metasurfaces into the time domain, enabling inverse-designed, deterministic synthesis of user-defined spectra for both classical optical pulses and single photons. Thanks to the phase-only nature of the transformation and the precise synchronization of the modulation waveform to the photon emission, substantial spectral reshaping is achieved without degrading single-photon purity or indistinguishability. The rapid reconfigurability of the PTPA further turns spectral engineering from tailoring photons into a programmable control knob for multiphoton interference with prospects for studies of partial distinguishability and boson sampling~\cite{Tichy2015,Renema2018}. Combined with low inter-code crosstalk, it also opens a route to code-division multiplexing of single photons.

The accessible spectral range and the number of distinguishable codes are currently bounded by the bandwidth and modulation depth of the RF chain, which also limit how faithfully sharp phase features are reproduced. High-bandwidth, low-$V_{\pi}$ thin-film lithium niobate modulators~\cite{He2019LN,Wang2018LNmod,Kharel2021} could substantially relax these limits, while integrated platforms with efficient fiber-to-chip coupling would reduce insertion loss for loss-sensitive quantum protocols. Beyond these improvements, the multi-peak photons could serve as tailored probes for quantum spectroscopy~\cite{dv49-gwsb}, and the broadband spread-spectrum photons, with a correspondingly narrower HOM dip, could improve the resolution of HOM-based sensing and imaging~\cite{Ndagano2022NP}. By separating spectral synthesis from photon generation, the PTPA allows a single quantum emitter operating under fixed conditions to deliver photons whose spectra are tailored, photon by photon, to different quantum tasks.

\addtocontents{toc}{\SkipTocEntry}

\makeatletter\xdef\mainrefcount{\the\c@NAT@ctr}\makeatother

\clearpage
\newpage
\addtocontents{toc}{\SkipTocEntry}
\section*{Methods}

\addtocontents{toc}{\SkipTocEntry}
\subsection*{Spectral shaping and HOM interference simulations}

In the spectral-shaping simulations, the incident optical field $E_{\mathrm{in}}(t)$ was modulated by the temporal phase $\varphi(t)$ obtained from the GS algorithm, and the output spectral field $E_{\mathrm{out}}(\omega)$ is given by Eq.~\ref{Temporal metasurface principle}.

For the laser-pulse simulations, $E_{\mathrm{in}}(t)$ was modeled as a Gaussian pulse with an amplitude FWHM of 4.24~ns (corresponding to an intensity FWHM of 3~ns). For the single-photon simulations, $E_{\mathrm{in}}(t)$ was modeled as an exponentially decaying wavepacket with an amplitude decay lifetime of 600~ps (corresponding to an intensity decay lifetime of 300~ps).

Simulations of programmable HOM interference and quantum beats were based on the temporal-mode overlap between the two modulated photons. Assuming an ideal beam splitter ($R=T=0.5$), the coincidence probability density for detecting one photon at each output port with a relative delay $\tau$ is given by~\cite{legero2003time}:
\begin{equation}
\begin{aligned}
P_{\mathrm{joint}}(&\tau)
= \frac{1}{4}\int \left| E_{\mathrm{in},1}(t)e^{i\alpha_{1}\varphi_{1}(t)}
E_{\mathrm{in},2}(t+\tau)e^{i\alpha_{2}\varphi_{2}(t+\tau)} \right.\\
&\qquad \left. - E_{\mathrm{in},2}(t)e^{i\alpha_{2}\varphi_{2}(t)}
E_{\mathrm{in},1}(t+\tau)e^{i\alpha_{1}\varphi_{1}(t+\tau)}
\right|^{2}\,\mathrm{d}t,
\end{aligned}
\label{HOM_sim}
\end{equation}
where $E_{\mathrm{in},1}(t)$ and $E_{\mathrm{in},2}(t)$ are the temporal wavepackets of the two incident photons. In these simulations, $\varphi_{1}(t)$ and $\varphi_{2}(t)$ shared the same temporal profile, and the modulation amplitude ratio $\gamma=\alpha_{1}/\alpha_{2}$ was varied from 0.1 to 1.0. Time-correlated coincidence histograms between detectors D1 and D2 were computed using Eq.~\ref{HOM_sim} and convolved with the measured instrument response function ($\sim$71~ps FWHM). The HOM visibility was then evaluated using Eq.~\ref{HOM visibility}.

\addtocontents{toc}{\SkipTocEntry}
\subsection*{High-resolution spectral measurements}

To resolve the fine spectral structures generated by the PTPA, optical spectra were measured using a piezo-scanned FP cavity, with the transmitted light detected by either a power meter or an SNSPD. The cavity has a free spectral range of 25.2~GHz and a spectral resolution of approximately 70~MHz (Supplementary Note 1), sufficient to resolve individual spectral components.

To calibrate the conversion between the cavity piezo voltage and optical frequency shift, a 782-nm CW laser was phase-modulated with a sinusoidal RF signal, and the resulting sidebands were measured using the FP cavity. The sideband spacing, equal to the applied RF frequency, was used to calibrate the frequency scale of the piezo scan.

To compensate for slow cavity drifts, an unmodulated reference spectrum (of either laser pulses or single photons) was recorded immediately after each modulated measurement, with the phase-modulation RF drive switched off. This reference was then used to correct the frequency drift.

\addtocontents{toc}{\SkipTocEntry}
\subsection*{Optical pulse generation and RF drive optimization}

For the classical spectral holography experiments (Fig.~\ref{Fig:laser}), 3-ns optical pulses were carved from a single-frequency CW laser using a lithium niobate amplitude modulator and subsequently injected into the PTPA (Extended~Data~Fig.~\ref{fig:setup}). To ensure synchronization, the drive signals for the amplitude modulator and the EO phase modulator were generated by two channels of the same AWG (Keysight). For single-photon experiments, the AWG was clocked by the synchronization output of the excitation laser, locking the modulation waveform to the single photons.

For each target spectrum, the temporal phase profile $\varphi(t)$ was first computed using the GS algorithm and converted into an RF drive waveform. Two global parameters were then optimized: the relative delay between the RF waveform and the incident optical signal (Gaussian laser pulses or single-photon wavepackets), and the RF drive amplitude. Although the GS algorithm assumes perfect temporal alignment, propagation delays in RF cables and optical fibers introduce timing offsets in practice. Likewise, the effective drive voltage depends on the AWG output, amplifier gain and RF cable losses. In the ideal model, the phase modulation spans from $-\pi$ to $+\pi$, corresponding to applied voltages of $-V_{\pi}$ and $+V_{\pi}$.

The parameters optimized in this global scan served as the starting point for perturbation-based optimization. At each iteration, a randomly perturbed RF waveform was applied, the resulting spectrum was measured, and the candidate waveform was accepted or rejected according to a simulated-annealing algorithm~\cite{doi:10.1126/science.220.4598.671}. Whereas the global scan adjusted only the relative delay and overall amplitude, this iterative procedure optimized the waveform itself, compensating for distortions arising from the non-ideal frequency response of the RF chain and modulator, thereby improving spectral reconstruction fidelity.

\addtocontents{toc}{\SkipTocEntry}
\subsection*{Quantum-dot single-photon source}

Single photons were generated by the local droplet-etched GaAs/AlGaAs QD, which was embedded in an n-i-p diode structure~\cite{Babin2021,Kersting2025,Yan2023}. The device was maintained at 3.6~K in a closed-cycle cryostat (Attocube). The QD was deterministically charged with a single electron by tuning the DC diode bias with a source meter (Keithley).

The QD was excited by 9-ps laser pulses with a repetition period of 12.66~ns, blue-detuned from the charged-exciton transition ($\sim$785~nm) by approximately 0.5 THz to enable longitudinal-acoustic-phonon-assisted excitation~\cite{Quilter2015a,Thomas2021a}. The experimental setup for phonon-assisted excitation is shown in Extended~Data~Fig.~\ref{fig:setup}. This low-dephasing excitation scheme, combined with electrical stabilization of the local charge environment by the diode, effectively suppressed spectral wandering. As a result, the measured emission linewidth was 1.32 times the natural linewidth over a 3-min integration time. The same excitation and bias conditions were used for all single-photon measurements (Figs.~\ref{Fig:single-photon}--\ref{Fig:matrix}).

\addtocontents{toc}{\SkipTocEntry}
\subsection*{HBT and HOM measurements}

In our experiments, HBT and HOM measurements were performed using SNSPDs (PHOTEC) with a low timing jitter ($\sim$50~ps). Coincidence histograms were acquired using a multi-channel time tagger (Swabian Instruments) in correlation mode (Extended~Data~Fig.~\ref{fig:setup}). The coincidence histograms were normalized to the mean reference-peak area within $\pm$40~ns of zero delay. The second-order correlation at zero delay, $g^{(2)}(0)$, was calculated as $A_{0}/A_{\mathrm{peaks}}$, where $A_{0}$ is the area of the zero-delay peak and $A_{\mathrm{peaks}}$ is the average reference-peak area. Each peak area was calculated by integrating the coincidences within $\pm$3~ns referenced to its center, a window sufficiently wide compared with the single-photon decay time of 300~ps (Extended~Data~Fig.~\ref{fig:spectrum_and_TRPL}). The coincidence counts in each time bin were assumed to follow independent Poisson distributions, with a standard deviation given by the square root of the recorded counts. These statistical uncertainties were propagated through peak integration and normalization to determine the uncertainties in $g^{(2)}(0)$~\cite{hadfield2007single} and raw HOM visibility. To account for the reduction in HOM visibility associated with a nonzero $g^{(2)}(0)$, the raw visibility $V_{\mathrm{raw}}$ was corrected as $V_{\mathrm{corrected}}=(1+2g^{(2)}(0))V_{\mathrm{raw}}$~\cite{Tomm2021b}. The uncertainty in the corrected HOM visibility thus arises from the uncertainties in $g^{(2)}(0)$ and $V_{\mathrm{raw}}$.

\addtocontents{toc}{\SkipTocEntry}
\subsection*{Crosstalk matrix computation}

In the simulations, the crosstalk matrix was calculated using Eqs.~\ref{decoded-spectrum} and \ref{matrix element}, with the RF bandwidth limited to 20~GHz, consistent with our experimental setup. Varying $B$ within the simulated range did not alter the saturation trend of EDOF with increasing matrix dimension. The integration bandwidth $B$ was set to 0.8~GHz (1.14$\times$ the input spectral FWHM) to balance spectral transmission under matched decoding and crosstalk suppression under mismatched decoding.

The crosstalk matrix is normalized to the mean of its diagonal elements,
\begin{equation}
    \widetilde{C}_{mn} = \frac{{C}_{mn}}{\frac{1}{N}\sum_{k=1}^{N}C_{kk}},
    \label{Matrix_norm}
\end{equation}
where $C_{mn}$ is defined in Eq.~\ref{matrix element} and $N$ is the matrix dimension.
The average crosstalk $X_{m}$ for the $m$th encoding code is given by
\begin{equation}
    X_{m} = \sum_{n\neq m}\frac{1}{N-1}\widetilde{C}_{mn}.
    \label{Each_state_crosstalk}
\end{equation}

\addtocontents{toc}{\SkipTocEntry}
\section*{Data availability}
The raw data that support the findings of this study are available from the corresponding authors upon reasonable request.

\addtocontents{toc}{\SkipTocEntry}
\section*{Code availability}
The code that has been used for this work is available from the corresponding authors upon request.

\addtocontents{toc}{\SkipTocEntry}
\section*{Acknowledgements}
We thank Prof.~Hai-Ou Li for the equipment support and N.~Viteritti for preparing the electrical contacts of the QD sample. F.L. acknowledges support from the National Key Research and Development Program of China (No.~2022YFA1204700), National Natural Science Foundation of China (No.~62635013), Zhejiang Provincial Natural Science Foundation of China (No.~LR25F040001), the Fundamental Research Funds for the Central Universities (No.~226-2026-00146), and the Self-initiated Research Projects funded by the State Key Laboratory of Extreme Photonics and Instrumentation.

\addtocontents{toc}{\SkipTocEntry}
\section*{Author contributions}

F.L. and J.-Y.Y., with contributions from Y.Z., conceived the project. H.-G.B. and A.L. grew the wafer and fabricated the GaAs QD sample. J.-Y.Y. and H.-Y.G. built the experimental setup. J.-Y.Y. performed the preliminary experiments. H.-Y.G. and J.-J.C. carried out the main experiments and performed the theoretical modeling. Y.Y., K.G., L.C. and Z.L. assisted with the experiments. H.-Y.G., J.-Y.Y., Y.Z. and F.L. analyzed the data and prepared the figures. D.-W.W., W.E.I.S., C.-W.Q., D.Z., L.Z., Z.L., Z.Z. and X.Y. provided supervision and expertise. H.-Y.G., J.-Y.Y., Y.Z. and F.L. wrote the manuscript with input from all authors.

\addtocontents{toc}{\SkipTocEntry}
\section*{Competing interests}
The authors declare no competing interests.

\addtocontents{toc}{\SkipTocEntry}
\section*{Additional information}
Supplementary information is available in the online version of the paper.

Correspondence and requests for materials should be addressed to
Jun-Yong Yan, Yunyan Zhang or Feng~Liu.

\clearpage

\setcounter{figure}{0}
\renewcommand{\thefigure}{\arabic{figure}}
\renewcommand{\figurename}{Extended Data Fig.}
\renewcommand{\theHfigure}{extended.\arabic{figure}}
\onecolumngrid

\begin{figure}[htbp]
\includegraphics[width=1.0\linewidth]{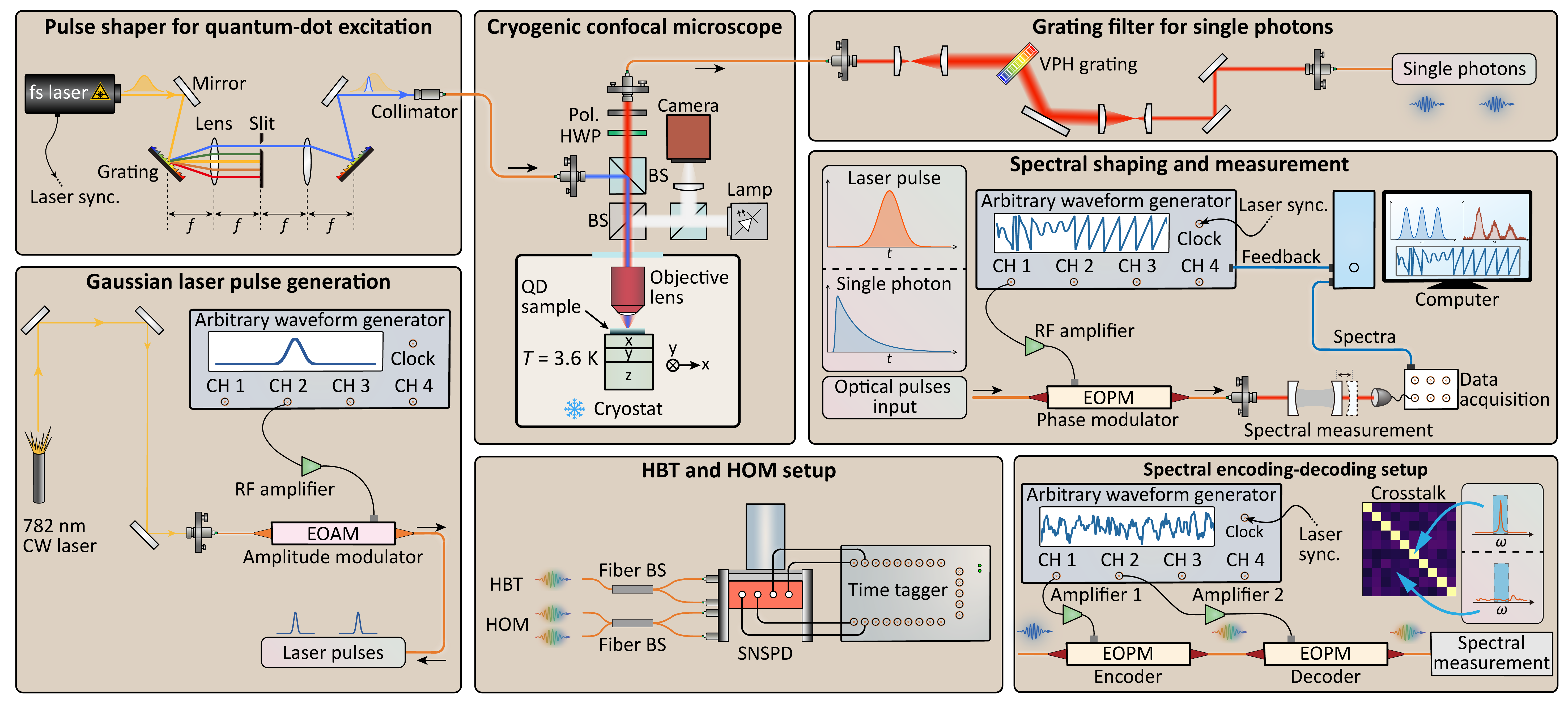}

\caption{\textbf{Experimental setup.} The setup comprises seven modules.
\textbf{Pulse shaper for quantum-dot (QD) excitation:} A 4$f$ pulse shaper comprising two gratings, two lenses and a slit converts femtosecond pulses into tunable picosecond pulses with a spectral width of 0.15~nm, which are fiber-delivered to the confocal microscope for QD excitation. The laser synchronization signal (Laser sync.) serves as the reference clock for spectral shaping.
\textbf{Gaussian laser pulse generation:} A 782-nm continuous-wave (CW) laser is carved into Gaussian pulses by an electro-optic amplitude modulator (EOAM) driven by an amplified RF waveform from the arbitrary waveform generator (AWG).
\textbf{Cryogenic confocal microscope:} Excitation pulses are focused onto a QD mounted on an XYZ nanopositioner in a cryostat at 3.6~K. Emitted single photons are collected through a half-wave plate (HWP) and polarizer (Pol.), and a lamp and an sCMOS camera are used for sample imaging.
\textbf{Grating filter for single photons:} A volume phase holographic (VPH) grating filter suppresses residual excitation light and phonon sidebands.
\textbf{Spectral shaping and measurement:} The AWG, synchronized with the femtosecond laser, generates a GS-designed RF waveform, which is amplified and applied to an electro-optic phase modulator (EOPM). The output spectrum is measured by scanning a piezo-tunable Fabry--P\'erot cavity, with the transmission detected by a power meter (laser pulses) or an SNSPD (single photons). A computer compares the measured and target spectra and feeds back to optimize the RF amplitude, relative delay and waveform.
\textbf{HBT and HOM setup:} Fiber beam splitters (BSs), SNSPDs and a multi-channel time tagger are used for HBT and HOM measurements.
\textbf{Spectral encoding--decoding setup:} Two EOPMs, driven by separate channels of the same AWG, serve as encoder and decoder. The encoder broadens the single-photon spectrum, and the decoder restores it under matched decoding or leaves it broadened otherwise. Their relative timing is optimized by scanning the delay between the two waveforms, and the decoded spectra are integrated within a rectangular spectral window to construct the crosstalk matrix.}
\label{fig:setup}

\end{figure}
\clearpage

\begin{figure*}[htbp]
\includegraphics[width=0.6\linewidth]{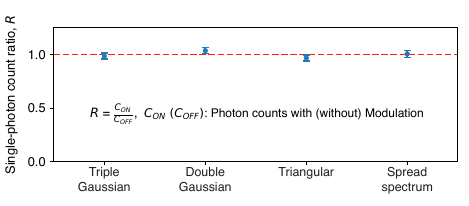}
\caption{\textbf{Ratio of single-photon counts with and without phase modulation.} The single-photon count ratio is defined as $R=C_{\mathrm{ON}}/C_{\mathrm{OFF}}$, where $C_{\mathrm{ON}}$ and $C_{\mathrm{OFF}}$ are the average photon counts with and without phase modulation, respectively. For all modulation cases shown, $R$ is close to unity, demonstrating spectral shaping without measurable additional loss. The uncertainties in the count ratios were obtained by propagating the standard deviations of the measured photon counts.}
\label{fig:Modulation loss}
\end{figure*}
\clearpage

\begin{figure}[htbp]
\includegraphics[width=.75\linewidth]{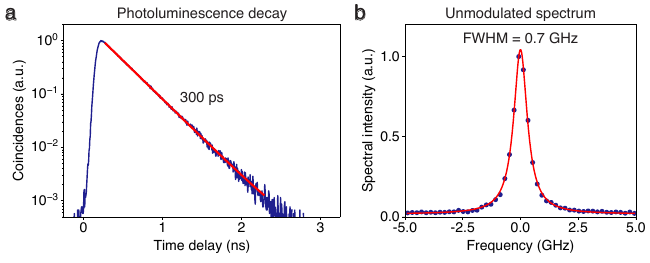}
\caption{\textbf{Time-resolved photoluminescence (TRPL) and spectrum of the QD.}
\textbf{a}, TRPL of the charged exciton state, yielding an exciton lifetime of $300$~ps and a corresponding Fourier-transform-limited linewidth of $0.53$~GHz. Blue dots represent the measured data, and the red line shows a single-exponential decay fit.
\textbf{b}, Spectrum of unmodulated single photons (blue dots), exhibiting a Lorentzian line shape with an FWHM of $0.7$~GHz, obtained from the fit (red line).}
\label{fig:spectrum_and_TRPL}
\end{figure}

\clearpage

\begin{figure}[htbp]
\includegraphics[width=1.0\linewidth]{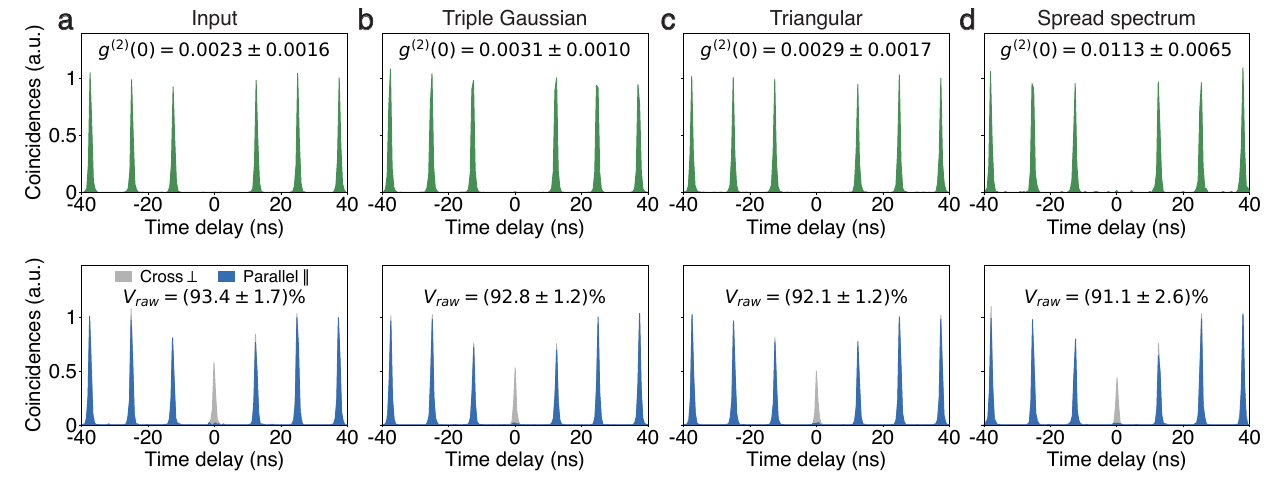}
\caption{\textbf{HBT and HOM coincidence histograms for the spectral profiles in Fig.~\ref{Fig:single-photon}e and f.}
HBT coincidence histograms (top, green) and HOM coincidence histograms (bottom, co-polarized in blue and cross-polarized in gray) for photons without modulation (\textbf{a}), with triple-Gaussian spectra (\textbf{b}), triangular spectra (\textbf{c}) and spread spectra (\textbf{d}). The uncertainties in $g^{(2)}(0)$ and $V_{\mathrm{raw}}$ arise from Poissonian fluctuations in the coincidence counts.}
\label{fig:Rawdata for fig-3}
\end{figure}

\clearpage

\begin{figure*}[htbp]
\includegraphics[width=1.0\linewidth]{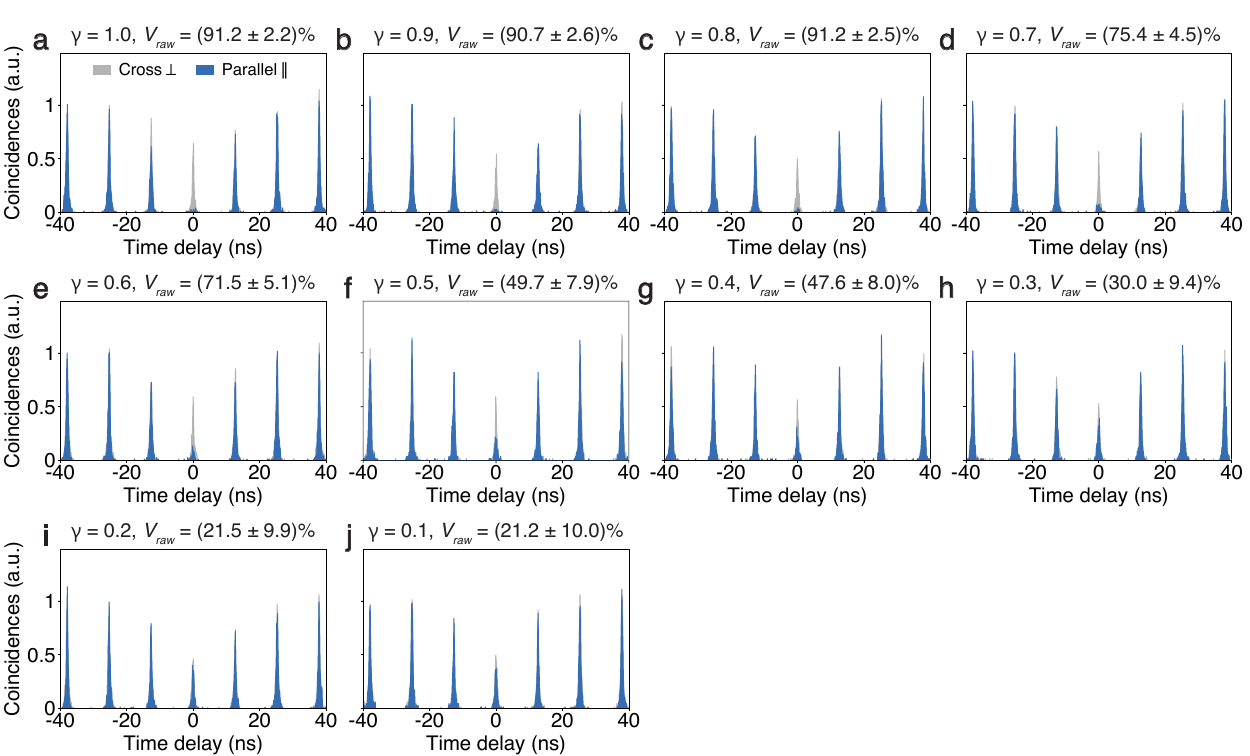}
\caption{\textbf{HOM coincidence histograms for tunable photon indistinguishability (Fig.~\ref{Fig:HOM-gate}d).} HOM coincidence histograms for modulation amplitude ratio $\gamma$ ranging from 0.1 to 1.0, with the raw HOM visibility tuned from $(21.2\pm10.0)\%$ to $(91.2\pm2.2)\%$. The uncertainties in $V_{\mathrm{raw}}$ arise from Poissonian fluctuations in the coincidence counts.}
\label{fig:Rawdata for fig-4}
\end{figure*}

\clearpage

\begin{figure*}[htbp]
\includegraphics[width=0.95\linewidth]{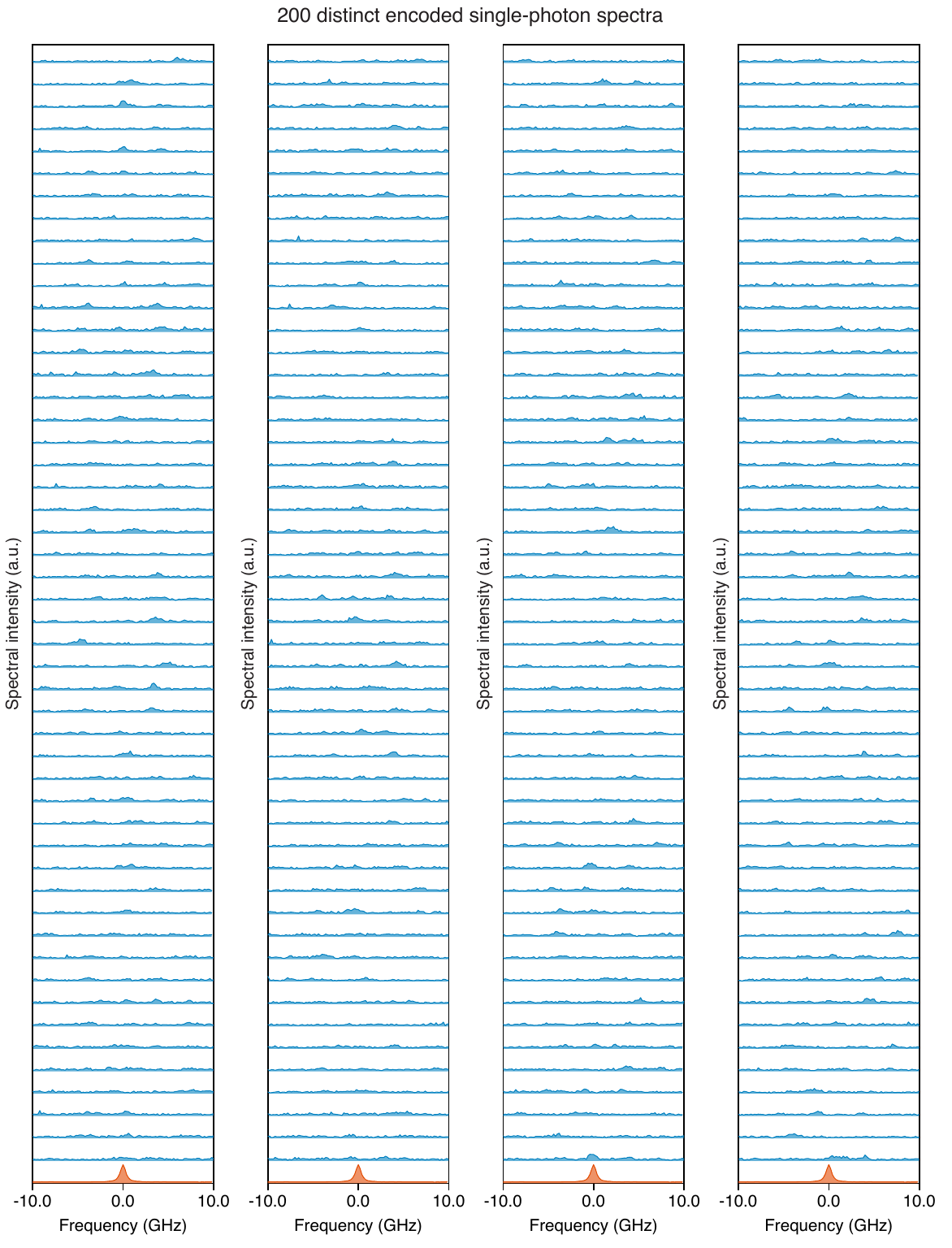}
\caption{\textbf{Single-photon spectra encoded with 200 spread-spectrum codes.} The 200 measured encoded spectra are displayed in four groups, each comprising 50 distinct spectra (blue) exhibiting substantial broadening compared with the input spectrum (orange), shown at the bottom of each group for reference.}
\label{fig:200-spread-spectra}
\vspace{-8.5pt}
\end{figure*}

\clearpage

\pdfinclusioncopyfonts=1
\let\section\SISection
\let\subsection\SISubsection
\makeatletter
\let\@afterindentfalse\@afterindenttrue
\@afterindenttrue
\makeatother
%\resetlinenumber[1]
\pdfbookmark[0]{Supplementary Information}{supplement}
\setcounter{equation}{0}
\setcounter{figure}{0}
\setcounter{table}{0}
\setcounter{section}{0}

\renewcommand{\figurename}{Supplementary Figure}
\renewcommand{\tablename}{Supplementary Table}
\renewcommand{\thefigure}{S\arabic{figure}}
\renewcommand{\thetable}{S\arabic{table}}
\renewcommand{\theequation}{S\arabic{equation}}
\renewcommand{\bibnumfmt}[1]{[S#1]}
\renewcommand{\citenumfont}[1]{S#1}

\renewcommand{\thesection}{\arabic{section}:}
\titleformat{\section}
  {\normalfont\bfseries\raggedright\LARGE}
  {\thesection}{1.0em}{}

\setcounter{subsection}{0}
\renewcommand{\thesubsection}{\arabic{subsection}}

\makeatletter
\renewcommand{\p@subsection}{}
\makeatother

\titleformat{\subsection}
  {\normalfont\bfseries\raggedright\Large}
  {Note~\thesubsection:}{0.6em}{}

\newcommand{\addsubtosi}[1]{%
  \addcontentsline{stoc}{subsection}{Note~\arabic{subsection}:~#1}
}
\titlespacing*{\section}{0pt}{1.5ex plus .2ex minus .2ex}{1.0ex}
\titlespacing*{\subsection}{0pt}{1.2ex plus .2ex minus .2ex}{0.8ex}
\setlength{\parindent}{2em}
\setlength{\parskip}{0pt}

\begingroup
\setcounter{page}{1}
\centering
{\large Supplementary Information for\par}
\vspace{0.4em}
{\Large\bfseries Synthesizing single-photon spectra with a programmable temporal-pixel array\par}
\vspace{1.5em}

{\renewcommand{\baselinestretch}{0.6}\normalsize

Hang-Yu~Ge, \textsuperscript{1,\,$\dagger$}
Jun-Yong~Yan, \textsuperscript{2,\,$\dagger$,\,*}
Jun-Ji~Chen, \textsuperscript{1}
Hans-Georg~Babin, \textsuperscript{3}
Yongzheng~Ye, \textsuperscript{1}
Kai~Gao, \textsuperscript{1}
Lulu~Chen,\textsuperscript{4}
Lai~Zhou, \textsuperscript{5}
Zhidong~Lyu, \textsuperscript{1}
Xianbin~Yu, \textsuperscript{1}
Zhaoyang~Zhang, \textsuperscript{1}
Di~Zhu, \textsuperscript{6}
Cheng-Wei~Qiu, \textsuperscript{2}
Da-Wei~Wang, \textsuperscript{7}
Arne~Ludwig, \textsuperscript{3}
Wei~E.~I.~Sha, \textsuperscript{1}
Yunyan~Zhang, \textsuperscript{4,\,*}
and Feng~Liu \textsuperscript{1,\,*}}

\vspace{1em}

{\raggedright\renewcommand{\baselinestretch}{1.1}\normalsize

\textsuperscript{1}State Key Laboratory of Extreme Photonics and Instrumentation,
College of Information Science and Electronic Engineering,
Zhejiang University, Hangzhou, China

\textsuperscript{2}Department of Electrical and Computer Engineering,
National University of Singapore, Singapore, Singapore

\textsuperscript{3}Experimental Physics VI, Ruhr University Bochum,
Bochum, Germany

\textsuperscript{4}College of Integrated Circuits, Zhejiang University, Hangzhou, China

\textsuperscript{5}Beijing Academy of Quantum Information Sciences, Beijing, China

\textsuperscript{6}Department of Materials Science and Engineering,
National University of Singapore, Singapore, Singapore

\textsuperscript{7}Zhejiang Key Laboratory of Micro-Nano Quantum Chips and Quantum Control,
School of Physics, Zhejiang University, Hangzhou, China\par}

\vspace{0.8em}

{\raggedright\renewcommand{\baselinestretch}{1.1}\normalsize
\textsuperscript{$\dagger$}These authors contributed equally to this work.\\
\textsuperscript{*}Corresponding authors:\\
\hphantom{\textsuperscript{*}}Jun-Yong Yan: jy.yan@nus.edu.sg\\
\hphantom{\textsuperscript{*}}Yunyan Zhang: yunyanzhang@zju.edu.cn\\
\hphantom{\textsuperscript{*}}Feng Liu: feng\_liu@zju.edu.cn\par}
\endgroup
\vspace{1.5em}

\vspace{4em}

\section*{Contents}
\begingroup
\fontsize{11pt}{14pt}\selectfont
\setcounter{tocdepth}{2}
\makeatletter
\@starttoc{stoc}
\makeatother
\endgroup

\newpage
\clearpage
\pdfbookmark[1]{Supplementary Text}{supplement.text}
\phantomsection
\section*{Supplementary Text}
\addcontentsline{stoc}{section}{Supplementary Text}

\subsection{Fabry--P\'erot cavity characterization}
\addsubtosi{Fabry--P\'erot cavity characterization}
\label{FP cavity characterization}

\begin{figure}[htbp]
    \includegraphics[width=1\textwidth]{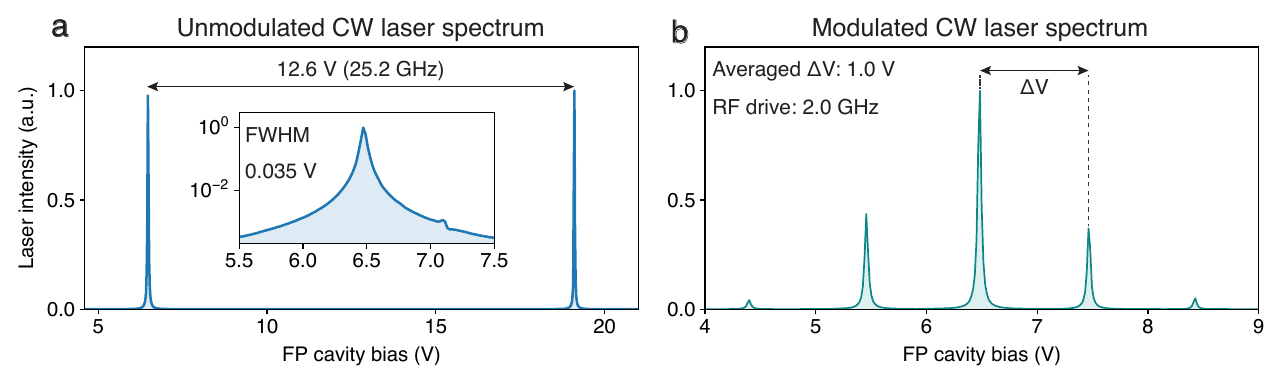}
    \caption{\textbf{Characterization and frequency calibration of the FP cavity.}
    \textbf{a}, Transmission spectrum of an unmodulated CW laser ($\sim$782~nm, linewidth $<100$~kHz), showing two resonance peaks corresponding to an FSR of 25.2~GHz. Inset, Lorentzian fit to a resonance peak, yielding a spectral resolution of 0.035~V (70~MHz).
    \textbf{b}, Transmission spectrum of the CW laser phase-modulated at 2~GHz. The average sideband spacing of $\Delta V=1.0$~V yields a voltage-to-frequency conversion factor of 2.0~GHz/V.}
\label{Extended Fig:FP-cavity}
\end{figure}

To characterize the Fabry--P\'erot (FP) cavity, a narrow-linewidth continuous-wave (CW) laser ($<100$~kHz) was injected into the piezo-tunable cavity. Scanning the piezo voltage over a 15-V range revealed two transmission peaks (Fig.~\ref{Extended Fig:FP-cavity}a). Lorentzian fits to the peaks yielded a voltage separation of 12.6~V and a linewidth of 0.035~V (Fig.~\ref{Extended Fig:FP-cavity}a, inset).

To calibrate the conversion between the piezo voltage and frequency shift, a 2-GHz sinusoidal RF signal was applied to the phase modulator, and the resulting sidebands were measured using the FP cavity. The average spacing between adjacent sidebands was $\Delta V=1.0$~V, yielding a voltage-to-frequency conversion factor of 2.0~GHz/V. Accordingly, the measured resonance spacing corresponded to a free spectral range (FSR) of 25.2~GHz. The measured linewidth of 0.035~V corresponded to 70~MHz, representing the resolution of the FP cavity given the negligible CW laser linewidth.

\clearpage
\newpage
\subsection{Principle of the Gerchberg--Saxton algorithm}
\addsubtosi{Principle of the Gerchberg--Saxton algorithm}
\label{GS algorithm principle}

\begin{figure}[htbp]
    \includegraphics[width=1.0\linewidth]{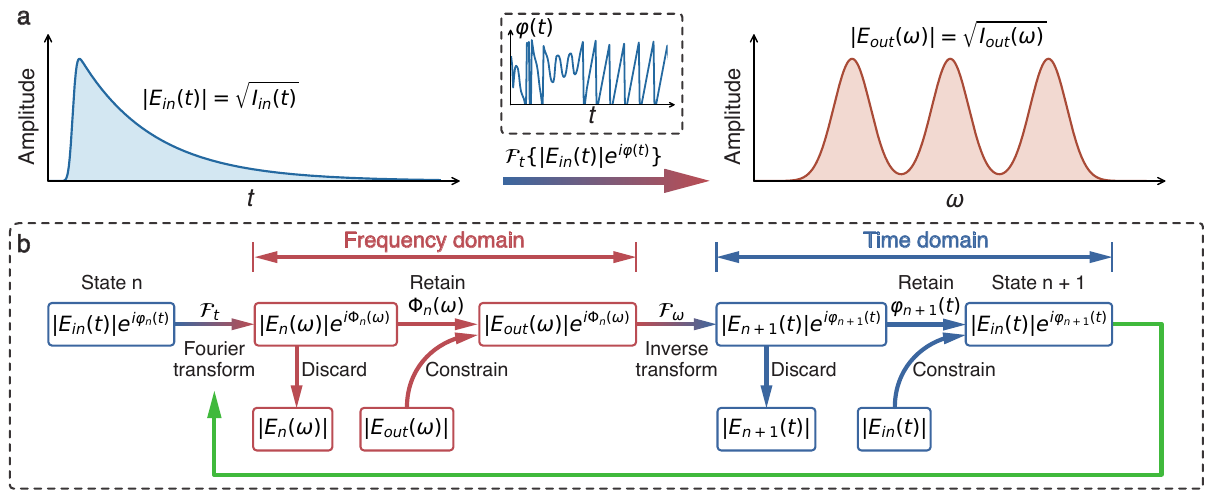}
    \caption{\textbf{Principle and procedure of the GS algorithm.} \textbf{a}, Input temporal amplitude $\lvert E_{in}(t) \rvert = \sqrt{I_{in}(t)}$ (left, blue) and target spectral amplitude $\lvert E_{out}(\omega) \rvert = \sqrt{I_{out}(\omega)} = \lvert\mathcal{F}_{t}\{\lvert E_{in} (t) \rvert e^{i\varphi(t)}\}\rvert$ (right, red). The input field is assumed to have a constant temporal phase. The phase profile $\varphi(t)$ (shown in the dashed box) given by the GS algorithm implements a phase-only transform between them. \textbf{b}, Schematic iterative procedure of the GS algorithm. At the $n$th iteration, the temporal field is Fourier-transformed to obtain its spectral amplitude $\lvert E_{n}(\omega) \rvert$ and phase $\Phi_{n}(\omega)$. The spectral amplitude is replaced by the target amplitude $\lvert E_{\mathrm{out}}(\omega) \rvert$, while the spectral phase $\Phi_{n}(\omega)$ is retained. After inverse Fourier transformation, the temporal amplitude is replaced by the input amplitude $\lvert E_{\mathrm{in}}(t) \rvert$, while the resulting temporal phase $\varphi_{n+1}(t)$ is retained for the next iteration. By alternately enforcing the spectral and temporal amplitude constraints, the GS algorithm iteratively determines the phase profile for the desired phase-only transformation.}
\label{fig:G-S-flowchart}
\end{figure}

The Gerchberg–Saxton (GS) algorithm~\cite{SI-gerchberg1972practical} was employed to retrieve a temporal phase profile $\varphi(t)$ that reshapes the input spectrum towards a prescribed target spectrum $\lvert E_{out}(\omega) \rvert$ (Fig.~\ref{fig:G-S-flowchart}a). Starting from an initial phase estimate, the algorithm iteratively refined the phase profile through alternating Fourier and inverse Fourier transformations, enforcing the prescribed amplitude constraints in both domains while preserving the corresponding phases (Fig.~\ref{fig:G-S-flowchart}b). This iterative process progressively reduced the discrepancy between the reconstructed and target spectral amplitudes while maintaining the input temporal amplitude. The resulting phase profile was then used to implement phase-only spectral shaping.

\clearpage
\newpage

\subsection{Spectral shaping parameter sweep}
\addsubtosi{Spectral shaping parameter sweep}
\label{parameter sweep}

Two experimental parameters critically determine the spectral-shaping performance of the programmable temporal-pixel array (PTPA): the RF drive amplitude and its relative delay with respect to the incident optical pulses. These parameters play roles analogous to the geometric design of a spatial metasurface and its alignment with an incident optical beam. Specifically, the RF drive amplitude determines the phase-modulation depth and thus the effective temporal phase profile, while the relative delay determines the temporal alignment between the programmed phase profile and the incident pulse. In the GS algorithm, ideal conditions are assumed, with the input pulse centered within the temporal phase-modulation window and the RF drive spanning $\pm V_{\pi}$, corresponding to a modulation depth of $\pm\pi$. In practice, however, propagation delays introduced by optical fibers and RF cables cause temporal misalignment, whereas the non-ideal frequency response and attenuation of RF components alter the applied waveform and its effective modulation depth. Consequently, jointly optimizing the RF drive amplitude and relative delay is essential for achieving the target spectral profiles.

\begin{figure}[htbp]
    \includegraphics[width=1.0\linewidth]{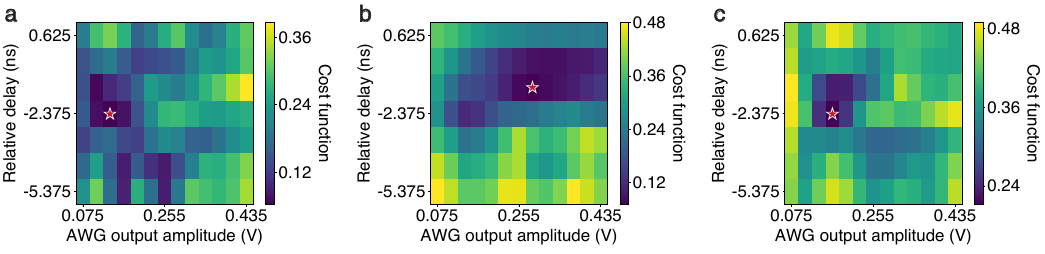}
    \caption{\textbf{Parameter scans for laser pulses spectral shaping.}
    \textbf{a--c}, Colormaps of the cost function obtained by jointly scanning the AWG output amplitude and the relative delay between the RF waveform and the input laser pulses. The cost function is defined as one minus the normalized cross-correlation between the measured and target spectra, with darker regions indicating better spectral agreement. For each scan, the parameter pair corresponding to the darkest point (marked with stars) is selected as the optimal global-scan solution. These parameters provide the initial conditions for subsequent perturbation-based waveform optimization. The three colormaps correspond to representative spectra selected from the ``Z'', ``J'', and ``U'' spectral holograms, respectively.}
\label{fig:parameter sweep}
\end{figure}

To identify the optimal parameter combination, we define a cost function based on the normalized cross-correlation of the measured and target spectral intensities:
\begin{equation}
\mathcal{L}=1-\max_{\ell}
\frac{
\displaystyle\sum_{k\in\mathcal{K}_{\ell}}
I_{\mathrm{meas}}(\omega_{k+\ell})
I_{\mathrm{tar}}(\omega_k)
}{
\sqrt{
\displaystyle\sum_k I_{\mathrm{meas}}^2(\omega_k)
\displaystyle\sum_k I_{\mathrm{tar}}^2(\omega_k)
}
},
\label{cost_function}
\end{equation}
where $I_{\mathrm{meas}}(\omega_k)$ and $I_{\mathrm{tar}}(\omega_k)$ denote the measured and target spectral intensities, respectively, $\ell$ represents the relative shift between the two spectra in sampling points, and $\mathcal{K}_{\ell}$ denotes the overlapping index range at a given shift.
The maximum correlation is obtained by scanning all relative shifts, and a lower cost indicates better agreement between the measured and target spectral profiles.
By scanning the arbitrary waveform generator (AWG) output amplitude and relative delay, we obtain a two-dimensional cost map (Supplementary Fig.~\ref{fig:parameter sweep}) and select the parameter combination corresponding to the minimum cost as the optimal global-scan solution. This solution provides an initial condition for further waveform-level refinement, in which random perturbations are applied to the RF waveform and a simulated annealing algorithm is used to optimize the resulting spectral profile.

\clearpage
\newpage

\subsection{Effective degrees of freedom of the crosstalk matrix}
\addsubtosi{Effective degrees of freedom of the crosstalk matrix}
\label{SVD and EDOF}

Using singular value decomposition (SVD) \cite{SI-tse2005fundamentals}, the $N\times N$ crosstalk matrix can be decomposed as $C=U\Sigma V^{\dagger}$, where $U$ and $V$ are unitary matrices and $\Sigma$ is a diagonal matrix with $\Sigma_{ii}=\sigma_i$. Equivalently, the matrix can be expressed as:
\begin{equation}
\begin{aligned}
    C=\sum_{k=1}^{N}\sigma_k\mathbf{u}_k\mathbf{v}_k^{\dagger},
\end{aligned}
\label{SVD}
\end{equation}
where $\mathbf{u}_k$ and $\mathbf{v}_k$ are the columns of $U$ and $V$, respectively, forming two orthonormal bases. This decomposition expresses the matrix as a superposition of mutually orthogonal response modes in the matrix space. The vectors $\mathbf{u}_k$ and $\mathbf{v}_k$ describe the distributions of the $k$th response mode across the encoding and decoding code indices, respectively, while $\sigma_k$ quantifies its weight. The distribution of singular values thus reflects the relative contributions of these modes to the overall encoding--decoding response.

To quantify the effective number of response modes, we define the fractional weight of the $k$th mode as $p_k=\sigma_k/\sum_i\sigma_i$ \cite{SI-pirkl2011reverberation}. The EDOF is then defined as the inverse of the sum of the squared fractional weights:
\begin{equation}
    \mathrm{EDOF}=\frac{1}{\sum_k p_k^2}
    =\frac{\left(\sum_k\sigma_k\right)^2}{\sum_k\sigma_k^2},
\label{EDOF-SI}
\end{equation}
For $N$ equally weighted modes, each has a fractional weight of $1/N$, yielding an EDOF of $N$. More generally, the EDOF represents the equivalent number of equally weighted modes for a non-uniform distribution of singular values. It provides a continuous measure of the effective dimensionality of distinguishable encoding--decoding responses.

\end{document}